\documentclass[12pt]{article}
\input{epsf}

\usepackage{graphicx}
\font\bm=cmmib10 at 10pt
\font\bms=cmmib10 at 7pt \textfont9=\bm \scriptfont9=\bms
\usepackage{amsfonts}
\mathchardef\balpha= "790B
\mathchardef\bbeta= "790C
\mathchardef\bTheta= "7902
\mathchardef\bzeta= "7910
\mathchardef\bOmega= "790A
\mathchardef\bGamma= "7900
\mathchardef\bDelta= "7901
\mathchardef\bPhi= "7908
\mathchardef\bphi= "791E
\mathchardef\bomega= "7921
\mathchardef\bxi= "7918
\mathchardef\bet= "7911
\mathchardef\brho= "791A
\mathchardef\btau= "791C
\mathchardef\bmu= "7916
\mathchardef\bvarpi= "7924
\mathchardef\btheta= "7912

\def\perthou{^o\!\!/_{\!\!oo}}

\def \lvec{(\kern-.26em(}
\usepackage{amsmath}
\usepackage{amssymb}
\usepackage{authblk}
\usepackage{url}
\def\pmb#1{\setbox0=\hbox{#1}%
\def \lvec{(\kern-.26em(}
\kern-.025em\copy0\kern-\wd0
\kern.05em\copy0\kern-\wd0
\kern-.025em\raise.0433em\box0 }
\begin{document}
\title{Keeling approximations for isotope delta values $\delta ^{13}$C of the atmosphere}
\author[1]{ W. A. van Wijngaarden}
\author[2]{ R. Hannon}
\author[3] {W. Happer}
\affil[1]{Department of Physics and Astronomy, York University, Canada}
\affil[2]{Independent Scientist, Soldotna, AK, USA}
\affil[3]{Department of Physics, Princeton University, USA}
\renewcommand\Affilfont{\itshape\small}
\date{\today}
\maketitle
\begin{abstract}
In a seminal paper published in 1958, {\it The concentrations and isotope abundances of atmospheric carbon dioxide in rural areas}, Charles Keeling  introduced a simple way to analyze diurnal changes in measured values of atmospheric CO$_2$ concentrations, $C$,  and isotope abundances $\delta^{13}$C.  This allowed him to accurately estimate the isotope delta values of local sources  of CO$_2$ that were responsible for the changes. Using Keeling's procedures without fully understanding  the conditions under which they are valid has led to some unfounded conclusions in later work, for example, that fossil fuel emissions have had little to do with the changing  atmospheric concentrations $C$ of CO$_2$ and isotopic delta values  $\delta ^{13}$C. 
\end{abstract}

\section{Introduction}
Misunderstandings of a seminal paper by Charles Keeling \,\cite{Keeling1}, {\it The concentrations and isotope abundances of atmospheric carbon dioxide in rural areas}, published in 1958 continue to lead to unfounded conclusions.  One example is a recent paper by J. Cohler and W. Soon\,\cite{CS}.   {\it Mathematical Falsification of the Fossil-Dominant Hypothesis for Rising Atmospheric CO$_2$ Using the Keeling Relation}. We will denote this paper as CS and we will refer to it to illustrate the  misunderstandings of Keeling's work. An equation numbered $n$ in that paper will be referred to as CS$(n)$. With respect to the title of CS, we note that in the hard sciences, physics, chemistry, astronomy, geology, {\it etc.}, hypotheses are falsified by  comparison to observations or experiments, not by mathematics. But mathematics is a valuable tool for making such comparisons.  In this note we review how to make correct use of Keeling plots.

\begin{figure}[h]
\begin{centering}
\includegraphics[height=80mm,width=.8 \columnwidth]{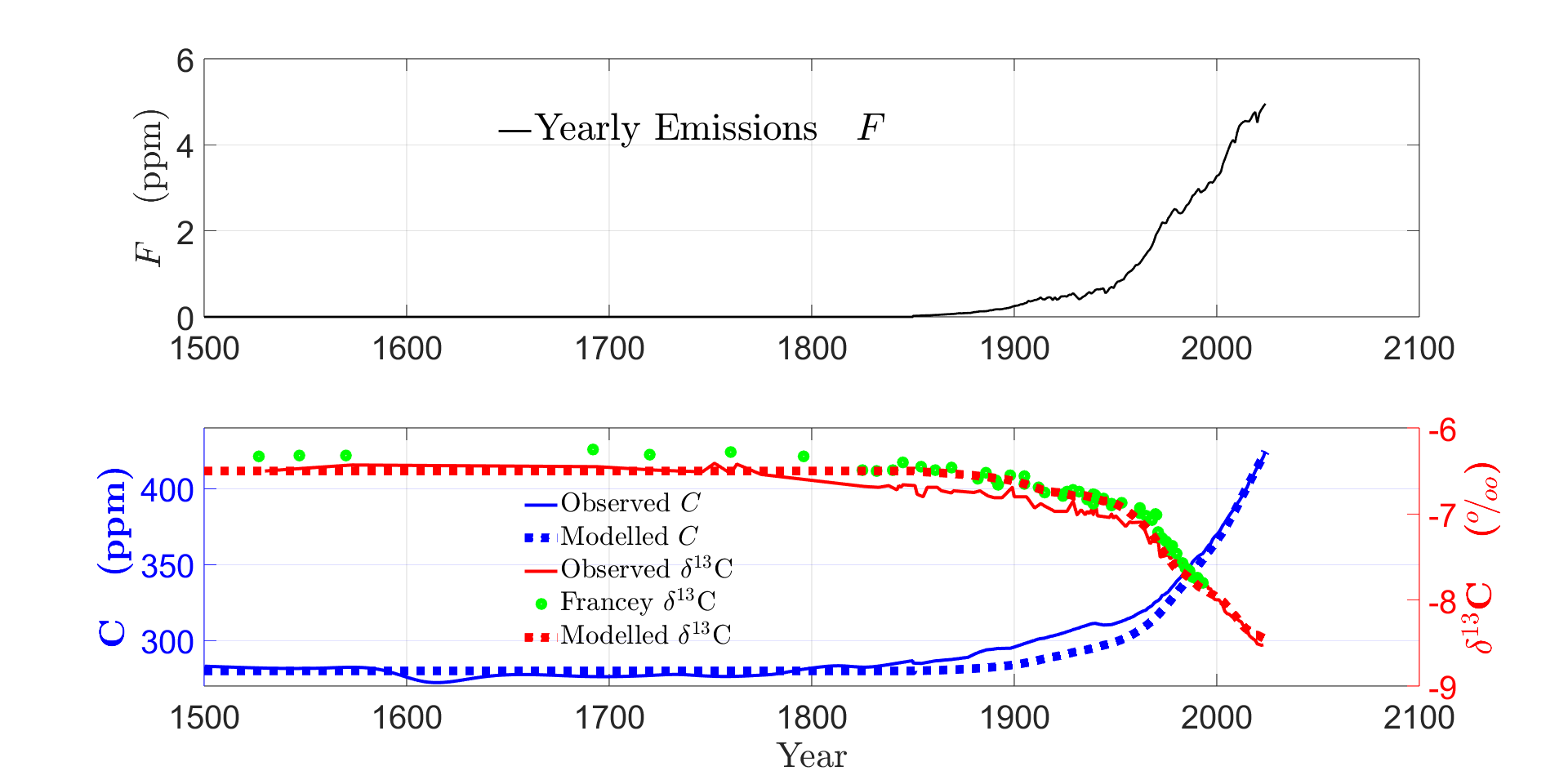}
\caption{{\bf Top.} Yearly fossil fuel emissions of CO$_2$ to the atmosphere,  1 ppm = 2.12 Pg = $2.12\times 10^{15}$ g.   The observational data is from reference\,\cite{emissions,Fried}.  {\bf Bottom.} The continuous blue line shows observed yearly averages of CO$_2$ concentrations $C$ in ppm  obtained from references \cite{Lan, Etheridge,Keeling0,MacFarling}. The continuous red line is observed isotope delta values $\delta^{13}$C found from references \cite{Rubino1,Rubino2, Keeling}. The green circles are independent measurements by Francey {\it et al.}\cite{Francey}. The  dotted lines are
model predictions from (\ref{ke8}) and (\ref{ke10}). The preindustrial concentrations of CO$_2$  were close to  $C_0= P= 280$ ppm and the preindustrial isotope delta values were close to $\delta^{13}{\rm C}_0 =\delta_{pv}= -6.5\,\perthou$.  }
\label{EC1}
\end{centering}
\end{figure}

There have been excellent previous papers about how misunderstandings of the basic science behind Keeling plots can lead to erroneous conclusions. A particularly good  example is, {\it On the application and interpretation of Keeling plots in paleoclimate research -- deciphering $\delta^{13}$C of atmospheric CO$_2$ measured in ice cores} by P. K\"ohler, H. Fischer, J. Schmitt and G Munhoven\,\cite{KFSM}.
We have been interested in this topic for some time, as summarized in the paper\,\cite{WH}, {\it Variation of atmospheric $^{12}$CO$_2$ and $^{13}$CO$_2$  from the year 1000 to 2024}, which we will refer to as WH.  An equation numbered by $n$ in WH will be referred to as WH$(n)$. Fig. \ref{EC1} shows atmospheric concentrations $C$ and isotope delta values $\delta^{13}{\rm C}$ predicted by WH if fossil fuel emissions are entirely responsible for the changes of $C$ and  $\delta^{13}{\rm C}$.  The simple model of Fig. \ref{EC1} accounts very well for observed variations of  $C$ and $\delta^{13}{\rm C}$,  especially over the past 75 years of improved measurement accuracies. The simple, two-parameter model of WH  is fully consistent with Keeling's original work\,\cite{Keeling1}, under the conditions of his experiments. 

When the atmosphere is out of equilibrium with preindustrial values of $C$ and $\delta^{13}{\rm C}$, the model assumes that the natural exchange process of atmospheric carbon isotopes with equivalents in the land and oceans, averaged over a few years, drive $C$ and $\delta^{13}{\rm C}$ back toward preindustrial equilibrium values. But the restoration rates are different for $C$  and $\delta^{13}{\rm C}$. For example, cyclic removal of CO$_2$ from the atmosphere during the summer by photosynthesis of land plants and the year-round return of CO$_2$ to the atmosphere by respiration drives  $\delta^{13}{\rm C}$ toward preindustrial values, but has negligible influence on the total atmospheric $C$.  A good summary of observational facts about atmospheric carbon isotopes can be found in the recent paper by Engelbeen, Hannon and Burton\,\cite{EHB}.

\section{Carbon isotope measurement units}
In {\it Notations and Definitions} at the beginning of their paper, CS define  C$_{12}$, C$_{13}$ and  C to be ``masses" of carbon isotopes $^{13}$C,  $^{12}$C and their sum $C=C_{12}+C_{13}$ ``in the atmospheric reservoir."  They then define $\hbox{$R =$ C$_{13}$/C$_{12}$}$  as the ``isotope ratio."  But
there is no question that $R$, is an abundance ratio or  molar ratio not a mass ratio. The mass ratio would  be approximately 13/12 times larger than the molar ratio. This difference, on the order of 10\%, is much larger than the small variations of isotope ratios, a few parts per thousand, that can be caused by fossil fuel emissions and other processes.

The use of the word ``masses" by CS to describe C, C$_{12}$ and C$_{13}$ is probably  a typographical error.  We will assume that when the symbols  C, C$_{12}$ and C$_{13}$  appear in CS, they refer to the numbers of nuclei of $^{12}$C and $^{13}$C in the atmosphere, or moles, not masses.

\section{What is the Keeling Plot?}
In one of his earliest experimental studies of atmospheric CO$_2$, summarized in the paper, {\it The concentration and isotope abundances of atmospheric carbon dioxide in rural areas}, Charles Keeling\,\cite{Keeling1} measured
 both the concentration of CO$_2$, which he denoted with the symbol  $\mu_{{\rm CO}_2}$, and the isotope delta value, $\delta^{13}{\rm C}$ of air. At a typical site in the northwestern part of the United States,  the values of $\mu_{{\rm CO}_2}$ and $\delta^{13}{\rm C}$ were measured near ground level 5 to 9 times over a 24 hour period.
The raw data is tabulated in Keeling's paper.  Especially in forested sites, Keeling found large variations of CO$_2$ concentration $\mu_{{\rm CO}_2}$ over 24 hour periods, with minima as low as  $\mu_{\rm CO_2} =308.5$ ppm in the day,  and with maxima as high as   $\mu_{\rm CO_2} =404$ ppm at night.    The isotope delta values had a similar diurnal cycle, with maxima as high as $-6.66\perthou $ in the day and minima around $-10.79 \perthou$ at night. Graphical displays of the data are shown in Fig. 1-6 of Keeling's paper.

To analyze his experimental data, Keeling assumed that the CO$_2$ concentration $\mu_{{\rm CO}_2}$ and the isotope delta value  $\delta^{13}{\rm C}$ were related by Eq. (1) of his paper,  which we write as
\begin{equation}	
\delta^{13}{\rm C}= I(C^{13})+M(1/\mu_{{\rm CO}_2} ).
\label{ke2}
\end{equation}
CS call (\ref{ke2}) the ``Keeling plot relation," and they display a version of it, in slightly different notation, as CS(4).
To determine which values of the parameters $I(C^{13})$ and $M$ gave the best fit to his measured values of $\delta^{13}{\rm C}$ and   $1/\mu_{\rm CO_2}$, 
Keeling used a least-squares procedure (linear regression) with (\ref{ke2}).  In the discussion section  Keeling writes,
\begin{quote}
The pronounced regularity with which the carbon isotope ratio follows changes in carbon dioxide concentrations suggests a simple cause for mutual variation in these quantities. When to air is added carbon dioxide differing in carbon isotopic abundance by a fixed amount from the carbon dioxide initially present in the air, changes in the carbon isotope ratio of the total atmospheric carbon dioxide will be proportional to the reciprocal of the molar concentration. If equation (1) is used to describe this relationship, the carbon isotope ratio of the carbon dioxide which brings about the change in concentration will be equal to the term I(C$^{13}$). Computed values of this term vary, for different stations, from $-21$ to $-25\perthou$, a range in isotope ratio which agrees well with the range found generally for the carbon of terrestrial plants. 
\end{quote}

The isotope delta value, $\delta^{13}{\rm C}$, which plays such an important role in these discussions, is measured in specially designed mass spectrometers which compare the isotopic abundances, $C_{12}$ and $C_{13}$, of a sample of interest with the abundances, $V_{12}$ and $V_{13}$, of a reference sample
\begin{eqnarray}	
\delta^{13}{\rm C}&=&\frac{C_{13}V_{12}}{C_{12} V_{13}}-1 =\delta_{cv}
\label{ke4}
\end{eqnarray}
Some authors, including CS, multiply the right side by a factor of 1000. We will use the direct, experimental value, quoted in units of $\perthou$ or $10^{-3}$.  Contemporary reference samples are called VPDB standards (Vienna Pee Dee Belemnite)\,\cite{PD}. Keeling's reference samples were nearly identical to modern VPDB standards.

We find it convenient to use the symbol $\delta_{cv}$, as in (\ref{ke4}) to denote isotopic abundance $\delta^{13}{\rm C}=\delta_{cv}$ of a sample $C$ of carbon with respect to a sample $V$ of VPDB carbon.  We define relative isotope abundances for any pair of carbon samples in an analogous way. For example, if X is a sample of carbon with $X_{13}$ atoms of $^{13}$C and $X_{12}$ atoms of $^{12}$C, and Y is a sample with $Y_{13}$ atoms of $^{13}$C and $Y_{12}$ atoms of $^{12}$C, the relative isotope abundance of the pair is
\begin{eqnarray}	
\delta_{xy}&=&\frac{X_{13}Y_{12}}{X_{12} Y_{13}}-1.
\label{ke4a}
\end{eqnarray}
The isotope delta values are very nearly  additive, that is, for three different carbon samples, $C$, $P$ and $V$
\begin{eqnarray}	
\delta_{cv}&=&\delta_{cp} + \delta_{pv}+\delta_{cp}\delta_{pv}\nonumber\\
&\approx& \delta_{cp} + \delta_{pv}.
\label{ke4b}
\end{eqnarray}
Measured isotope delta values (\ref{ke4}) or (\ref{ke4a}) for natural carbon samples can be positive or negative. Their magnitudes rarely exceed a few per cent, which justifies the second line of (\ref{ke4b}).

The absolute value of the ratio $V_{13}/V_{12}$, which CS refer to as $R_{\rm std}$, is measured to be close to $R_{\rm std}=0.0111$. Some recent measurements, in chronological order from top to bottom, are
\begin{equation}	
R_{\rm std}=\frac{V_{13}}{V_{12}}=\left \{\begin{array}{l}0.0111802\,\cite{aPD}\\
0.0111105\,\cite{bPD} \end{array}\right . 
\label{ke6}
\end{equation}
The small difference in the two measurements is of no consequence for our discussions, but the later one, reported by Dunn {\it et al.}\,\cite{bPD} in the year 2024, may be more accurate than the earlier one reported by Werner and Brand\,\cite{aPD} in 2001. 
\section{Model  values of $C$ and  $\delta^{13}{\rm C}$}
To make the subsequent discusson less abstract, we will illustrate it with  the two-parameter model of WH, which is reviewed in Section {\bf\ref{b}} of the Appendix. As shown in Fig.\ref{EC1}, the modeled values of  $C$ and  $\delta^{13}{\rm C}$ are very nearly the same as the observed values, so model comparisions to assumptions about Keeling plots will hardly differ from discussions of observed values.  In WH, the atmospheric values of $C$ and $\delta^{13}{\rm C}$ are calculated from emission rates $F$ of fossil-fuel CO$_2$ with two equations, WH(52) and WH(57), which we write as
\begin{equation}	
C- P =\int_{t_0}^t dt'\, e^{-\gamma_1(t-t')}F'.
\label{ke8}
\end{equation}
and 
\begin{equation}	
C \delta_{cp}= \int_{t_0}^t dt'\,e^{-\gamma_2(t-t')}F'\delta_{fp} .
\label{ke10}
\end{equation}
Here $C=C(t)$ is the total amount of carbon in the atmosphere at the observation time $t$ and $F'=F(t')$ is the flux of fossil fuel carbon into the atmosphere at the source time $t'$.  In accordance with (\ref{ke4b}), the isotope delta values of (\ref{ke10}) are $\delta_{cp} = \delta_{cv}-\delta_{pv}$ and $\delta_{fp}=\delta_{fv}-\delta_{pv}$.  $P=C(t_0)$ denotes {\it preindustrial} amount of carbon in the atmosphere at the time $t_0$ when fossil fuel emissions became important. The values of the preindustrial carbon parameters are
\begin{equation}	
P = 280 \hbox{ ppm}, \quad \hbox{and}\quad \delta_{pv} = -6.5 \perthou .
\label{ke12}
\end{equation}
The quantity $F(t')$ is the flux (ppm y$^{-1}$) of fossil-fuel carbon into the atmosphere at a time $t'$ after the beginning of the industrial era. For concreteness, we have assumed that the industrial era began in the year $t_0 =$ 1850.   A good fit between the predictions of  (\ref{ke8}) and (\ref{ke10}) and observations is found if the decay constants that occur on the right sides of (\ref{ke8}) and (\ref{ke10}) are chosen to be
\begin{equation}	
1/\gamma_1=\tau_1=60 \hbox{ y} \quad\hbox{and}\quad1/\gamma_2=\tau_2=8 \hbox{ y} .
\label{ke14}
\end{equation}

Equations like (\ref{ke8}) and (\ref{ke10}) are common in all branches of quantitative science. On the left of the equal sign are the values of some observed quantity. For example, in (\ref{ke8}) the observed quantity, $C-P$, is the amount by which the number of carbon atoms $C=C(t)$ in the atmosphere at time $t$ exceeds its preindustrial value $P=C(t_0)$.
The equations assume that the quantity to the left of the equal sign is the sum of {\it source}  contributions from all earlier times, $t'<t$.
The sum of these contributions is shown to the right of the equal sign. 

The contributions from a time interval $dt'$ centered on a past time $t'$ are the product of a source increment and an {\it impulse response function}\,\cite{IRF}, which determines what fraction of the increment produced at time $t'$ remains at the observation time $t$. In economics\,\cite{PVF} the  impulse response function is called the {\it present value factor} or the {\it discount factor}. In physics the impulse response function is often called the {\it Green's function}\,\cite{Green}. For example, in (\ref{ke8}) the increment of carbon atoms added to the atmosphere by fossil fuel combustion during the time interval $dt'$ centered on the past time $t'$ is $F(t')dt'$, and the impulse response function is $e^{-\gamma_1(t-t')}$. In economics the product, $r_1=\gamma_1\times 1$ year, would be called the discount rate. For this analogy, the annual discount rate for $C$ of (\ref{ke8}) would be $r_1=1/60 = 1.67$\%. The discount rate for $C \delta_{cp}$ of (\ref{ke10})  is $r_2=1/8 = 12.5$\%.

\section{ How the Keeling plot (\ref{ke2}) follows from (\ref{ke8}) and (\ref{ke10})}
The duration of Keeling's early experiments\,\cite{Keeling1} never exceeded $t-t_0= 1$ day.  Therefore, the response function of (\ref{ke10}) and (\ref{ke8}) always had values in the intervals
\begin{equation}	
1\ge  e^{-\gamma_2(t'-t_0)}\ge  e^{-1\hbox{ day}/8\hbox{ year}}=0.9997
\label{ke20}
\end{equation}
and
\begin{equation}	
1\ge  e^{-\gamma_1(t'-t_0)}\ge  e^{-1\hbox{ day}/60\hbox{ year}}=1.0000
\label{ke22}
\end{equation}
Neither response function differs appreciably from unity. Therefore, if we assume the values of $F$ and $\delta_{fp}$ are independent of time,  we can simplify (\ref{ke8}) and (\ref{ke10}) to
\begin{equation}	
C- P = F(t-t_0),
\label{ke28}
\end{equation}
and 
\begin{eqnarray}	
C \delta_{cp}&=& \delta_{fp} F(t-t_0)\nonumber\\
&=&\delta_{fp}(C- P).
\label{ke30}
\end{eqnarray}
Adding a factor $C\delta_{pv}$ to both sides of (\ref{ke30}), and recalling from (\ref{ke4b}) that $\delta_{cp}+\delta_{pv} = \delta_{cv}$ and $\delta_{fp}+\delta_{pv} = \delta_{fv}$, we write (\ref{ke30}) as
\begin{equation}	
C \delta_{cv}= C\delta_{fv}-P\delta_{fp}
\label{ke32}
\end{equation}
Dividing both sides of (\ref{ke32}) by $C$ we find the Keeling plot relation (\ref{ke2}).

\begin{equation}	
\delta_{cv}= \delta_{fv}-P\delta_{fp}(1/C).
\label{ke34}
\end{equation}
Comparing (\ref{ke34}) with Keeling's original equation (\ref{ke2}) we see that
\begin{equation}	
 \delta_{cv}=\delta^{13}{\rm C},\quad \delta_{fv} = I(C^{13})\quad \hbox{and}\quad P\delta_{fp} = -M.
\label{ke36}
\end{equation}
The Keeling plot relation (\ref{ke2}), derived as (\ref{ke34}) above, only works for the conditions (\ref{ke20}) and (\ref{ke22}) of Keeling's original experiments\,\cite{Keeling1}.  That is, the observation times must be so short that the atmosphere cannot make significant, globally averaged adjustments through exchanges of carbon isotopes with the land and oceans.
\section{Beyond the Keeling plot?}
CS and others have argued that one can use Keeling plots to analyze successive measurements of $C$ and $\delta^{13}$C taken over periods of years, decades or longer. Especially during the past 75 years such data is available from a network of well-calibrated observatories established by Charles Keeling. As explained below, the extension of Keeling's  analysis to time intervals much longer than the day or less of his  original measurements often makes no scientific sense.  But useful information can be obtained by using extensions of Keeling's data analysis, as discussed by Miller and Tans\,\cite{Miller}. 

CS give special prominence to the equation
\begin{equation}	
\frac{d}{dC}\left (C \delta_{cv}\right)= \delta_{{\bf \dot c} v},
\label{bkp2}
\end{equation}
which they denote as CS(2). In (\ref{bkp2})  $\delta_{{\bf \dot c} v}$ is the isotope delta value of the net carbon added to the atmosphere in a short time interval $dt$, but averaged over the entire surface of the Earth. We will call it the {\it added carbon delta value}. It's precise definition is
\begin{equation}	
\delta_{{\bf \dot c} v}=\frac{V_{12}(dC_{13}/dt)}{V_{13}(dC_{12}/dt)}-1.
\label{bkp4}
\end{equation}
Eq. (\ref{bkp2}) does not occur in Keeling's seminal paper\,\cite{Keeling1} or in Miller and Tans \,\cite{Miller}. But it is sometimes called the differential form of  the Miller-Tans equation.   Eq. (\ref{bkp2}) is valid and independent of models, provided that $|\delta_{{\bf \dot c} v}|\ll 1$.  A model-free derivation of (\ref{bkp2}) is given in Section {\bf \ref{a}}.

The added carbon delta value, $\delta_{{\bf \dot c} v}$,  cannot be measured directly. Isotope delta values of added carbon vary with location on Earth's surface and with the time of year.  In contrast, the concentration $C^k$ of well-mixed atmospheric carbon and its isotopic delta value $ \delta_{cv}^k$ can be measured with some accuracy at the time $t^k$.  Then we can use (\ref{bkp2}) to numerically estimate  $\delta_{{\bf \dot c} v}$, based on measurements at time $t^k$ and a later time $t^j$ as
\begin{equation}	
\delta_{{\bf \dot c} v}\approx  \frac{C^j \delta_{cv}^j-C^k \delta_{cv}^k}{C^j-C^k}
\label{bkp4a}
\end{equation}
If $\delta_{{\bf \dot c} v}$ is independent of time $t$ or atmospheric carbon content $C$, determining the slope of a plot of $C \delta_{cv}$ versus C, as in a Miller-Tans plot\,\cite{Miller}, can be used to estimate  $\delta_{{\bf \dot c} v}$ during the time period of the measurements. Nice examples of the correct use of Keeling plots and Miller-Tans plots can be found in the work of Al Shalan {\it et al.}\,\cite{Shalan}, {\it Methane emissions in Kuwait: Plume identifation, isotopic characterization and inventory verification}.

\begin{figure}[h]
\begin{centering}
\includegraphics[height=80mm,width=.8 \columnwidth]{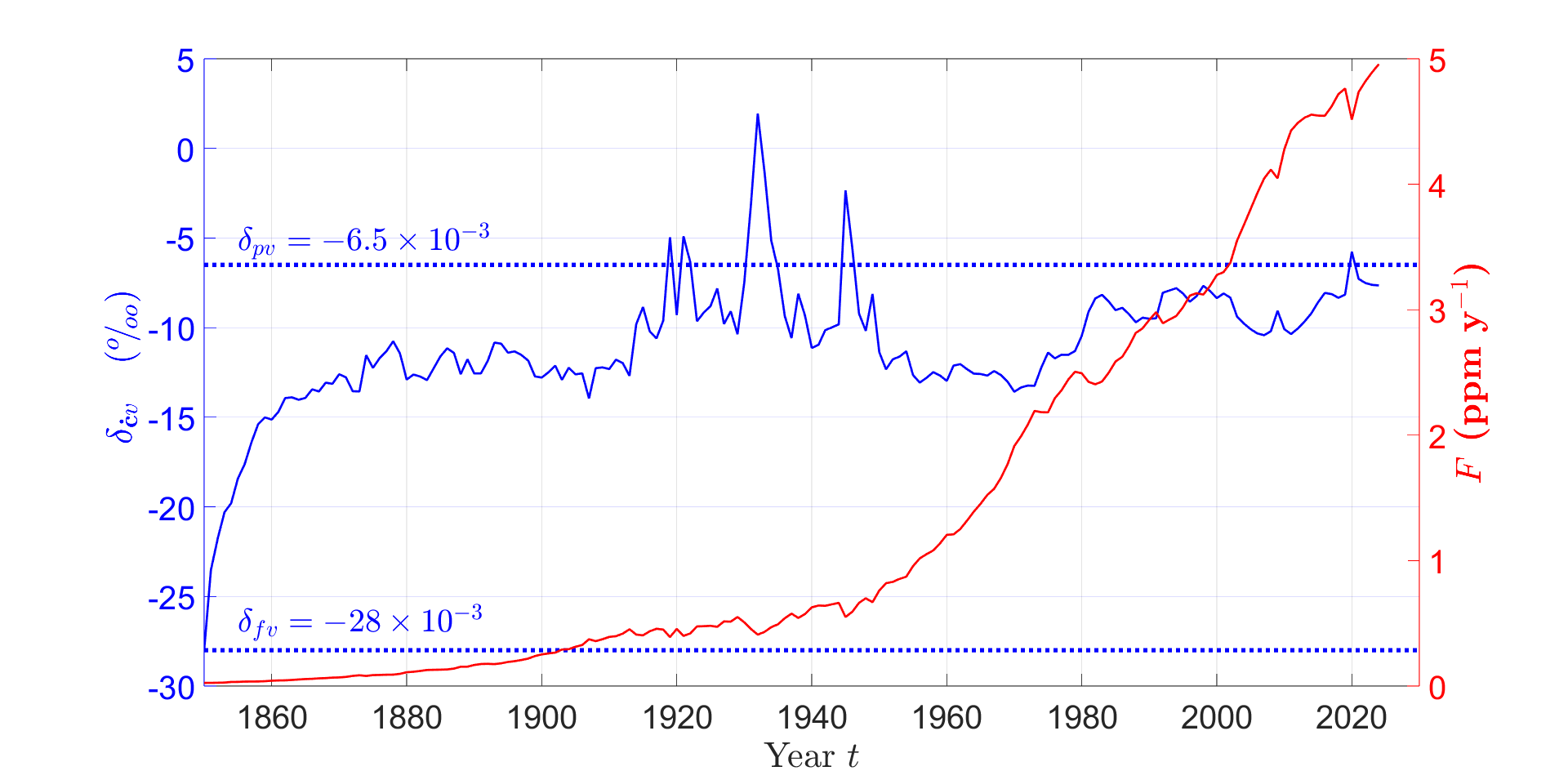}
\caption{The continous red line gives the annual CO$_2$ emissions, $F$, from fossil fuels in ppm equivalents shown on the right vertical axis. Data sources are given in Fig. \ref{EC1}. The continuous blue line  shows isotope delta values $\delta_{{\bf \dot c} v}$ of (\ref{bkp4}) or (\ref{bkp16}) for annual increments of CO$_2$ to the atmosphere since the beginning of the industrial era. Values are shown on the left vertical axis. The spikes in $\delta_{{\bf \dot c} v}$ correspond to the emission slowdowns in the years of the great depression, other economic downturns and the covid pandemic.}
\label{Keeling1}
\end{centering}
\end{figure}

If $\delta_{{\bf \dot c} v}$ is independent of time, one can integrate (\ref{bkp2}) for the time $t_0$ of the beginning of the industrial era when $C=C(t_0)=P$ and 
$ \delta_{cv}= \delta_{pv} = -6.5 \perthou$  to a later time $t$ to find
\begin{equation}	
C \delta_{cv}-P\delta_{pv}= \delta_{{\bf \dot c} v}(C-P),
\label{bkp4a}
\end{equation}
or
\begin{equation}	
\delta_{cv}= \delta_{{\bf \dot c} v}+(\delta_{pv}-\delta_{{\bf \dot c} v})\frac{P}{C}.
\label{bkp4b}
\end{equation}
Eq. (\ref{bkp4b}) is the Keeling plot formula (\ref{ke2}),  if we make the identifications
\begin{equation}	
\delta_{cv}= \delta^{13}{\rm C},\quad \delta_{{\bf \dot c} v}=I(C^{13}),\quad\hbox{and}\quad (\delta_{pv}-\delta_{{\bf \dot c} v})P=M.
\label{bkp4c}
\end{equation}
But for time periods of many years there is no theoretical basis for (\ref{bkp4a}) or (\ref{bkp4b}) since they assume  a time-independent value of the added carbon isotope delta value
$\delta_{{\bf \dot c} v}.$  As shown in Fig. \ref{Keeling1}, over time scales of decades, 
 $\delta_{{\bf \dot c} v}$ can have a very strong and complicated dependence on time.
 
The form of (\ref{bkp2}) is model-independent, but it is of little use for understanding what has driven changes in the values of atmospheric $C$ and $\delta^{13}$C.  However,  (\ref{bkp2}) is a useful constraint that any model of the time evolution of atmospheric carbon must satisfy. For example, consider the simple model of WH. Differentiating (\ref{ke8}) with respect to time we find
\begin{equation}	
\frac{d}{dt}\left(C- P\right)=\frac{d}{dt}C =F-\gamma_1\int_{t_0}^t e^{-\gamma_1(t-t')}F(t') dt'.
\label{bkp6}
\end{equation}
Using (\ref{ke8}) we can write (\ref{bkp6}) as
\begin{equation}	
\frac{d}{dt}C =F-\gamma_1(C-P).
\label{bkp8}
\end{equation}
Differentiating (\ref{ke10}) with respect to time we find
\begin{equation}	
\frac{d}{dt}\left (C \delta_{cp}\right)= F \delta_{fp}-\gamma_2 \int_{t_0}^t e^{-\gamma_2(t-t')}F(t')\delta_{fp}dt' .
\label{bkp10}
\end{equation}
Using (\ref{ke10}) we can write (\ref{bkp10}) as
\begin{equation}	
\frac{d}{dt}\left (C \delta_{cp}\right)= F \delta_{fp}-\gamma_2 C \delta_{cp}.
\label{bkp12}
\end{equation}
Adding $\delta_{pv}dC/dt$ to both sides of (\ref{bkp12})  we find 
\begin{equation}	
\frac{d}{dt}\left (C \delta_{cv}\right)=  F \delta_{fp}-\gamma_2 C\delta_{cp}+\frac{dC}{dt}\delta_{pv}.
\label{bkp14}
\end{equation}
Eqs.  (\ref{bkp8}) and (\ref{bkp12}),  differential versions of the integral equations (\ref{ke8}) and (\ref{ke10}), are called {\it leaky integrator} equations\,\cite{li}. In electronics,  (\ref{ke8}) and (\ref{ke10})  describe the simplest {\it low pass filters}\,\cite{filter}, for the time-dependent input ``signals" $F$ and $F\delta_{fp}$, which produce filtered output signals $C-P$ and $C\delta_{cp}$.
Eqs.  (\ref{bkp2}), (\ref{bkp8}) and (\ref{bkp14}) imply that 
\begin{eqnarray}	
\delta_{{\bf \dot c} v}&=&\frac{ F \delta_{fv}-\gamma_2 C\delta_{cp} -\gamma_1(C-P)\delta_{pv}}{F-\gamma_1(C-P)}.
\label{bkp16}
\end{eqnarray}

Fig. \ref{Keeling1} shows the values of $\delta_{{\bf \dot c} v}$ calculated with (\ref{bkp16}) since the beginning of the industrial era.
Only during the first few years of the industrial era, when the atmosphere was still nearly in preindustrial equilibrium, was the added carbon  delta value nearly equal to the representative isotope delta value of fossil-fuel carbon emissions, $\delta_{{\bf \dot c} v}\approx\delta_{fv}= -28 \perthou$. Within two decades, exchanges of carbon isotopes with land and ocean reservoirs increased the added carbon delta value  to $\delta_{{\bf \dot c} v} \approx  -13 \perthou$. CS noted that Keeling plots for values of $C$ and $\delta^{13}$C over many years also give this same estimate  $\delta_{{\bf \dot c} v} \approx  -13 \perthou$ for net carbon additions during most of the industrial era. But without fossil fuel emissions, there would  have been no changes of $C$ and $\delta^{13}$C, as shown by Fig. \ref{EC1}. After a few years of fossil fuel emissions, the isotope delta values $\delta_{{\bf \dot c} v}$ of carbon additions to the atmosphere are larger than the isotope delta values  $\delta_{fv} = -28 \perthou$ because the huge reservoirs of carbon in the ocean and land are exchanging comparable amounts of carbon with the atmosphere and trying to drive the isotope delta value back to the preindustrial limit, $\delta_{pv} = -6.5 \perthou$.

Because of the long response times, $\tau_1=1/\gamma_1=60$ years and  $\tau_2=1/\gamma_2=8$ years, in the expressions (\ref{ke8}) and  (\ref{ke10}), the atmosphere acts like a {\it low pass filter}\,\cite{filter} that prevents either the concentration $C$ of CO$_2$, or the product C$\,\delta^{13}$C, from responding to rapid changes of fossil fuel emissions $F$.
But we see from the second line of  (\ref{ke30}) that $\delta_{{\bf \dot c} v}$ contains unfiltered source terms $F$.
The ``spikes" of added carbon delta values, $\delta_{{\bf \dot c} v}$, shown in Fig. \ref{Keeling1} are caused by decreases in fossil fuel emissions during economic slowdowns. Atmospheric feedbacks cannot follow short-term changes of $F$.
During economic slowdowns the feedbacks overcompensate as they try to restore $\delta_{cv}$ to its preindustrial value  $\delta_{pv}=-6.5 \perthou$.

\begin{figure}[h]
\begin{centering}
\includegraphics[height=80mm,width=.8 \columnwidth]{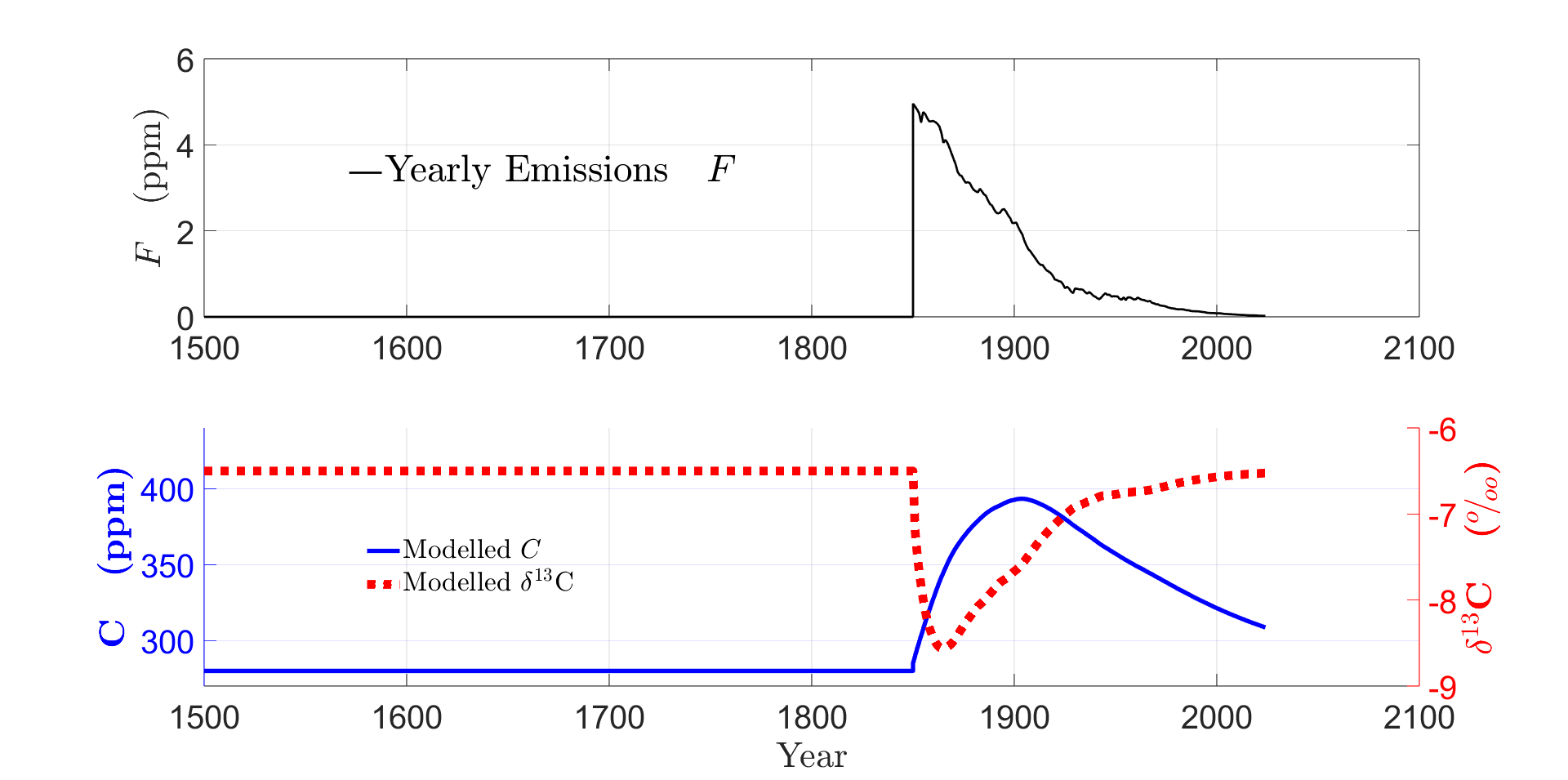}
\caption{{\bf Top.} Time reversed emission scenario to that of Fig. \ref{EC1}. The industrial era begins with maximum emissions in the year 1850 and decreases in subsequent years. {\bf Bottom.} The emissions profile of the top panel, together with   (\ref{ke8}) and (\ref{ke10})  gives the continuous blue-line prediction of $C$ and the dotted red-line prediction of $\delta^{13}$C.  }
\label{EC2}
\end{centering}
\end{figure}
\begin{figure}[h]
\begin{centering}
\includegraphics[height=80mm,width=.8 \columnwidth]{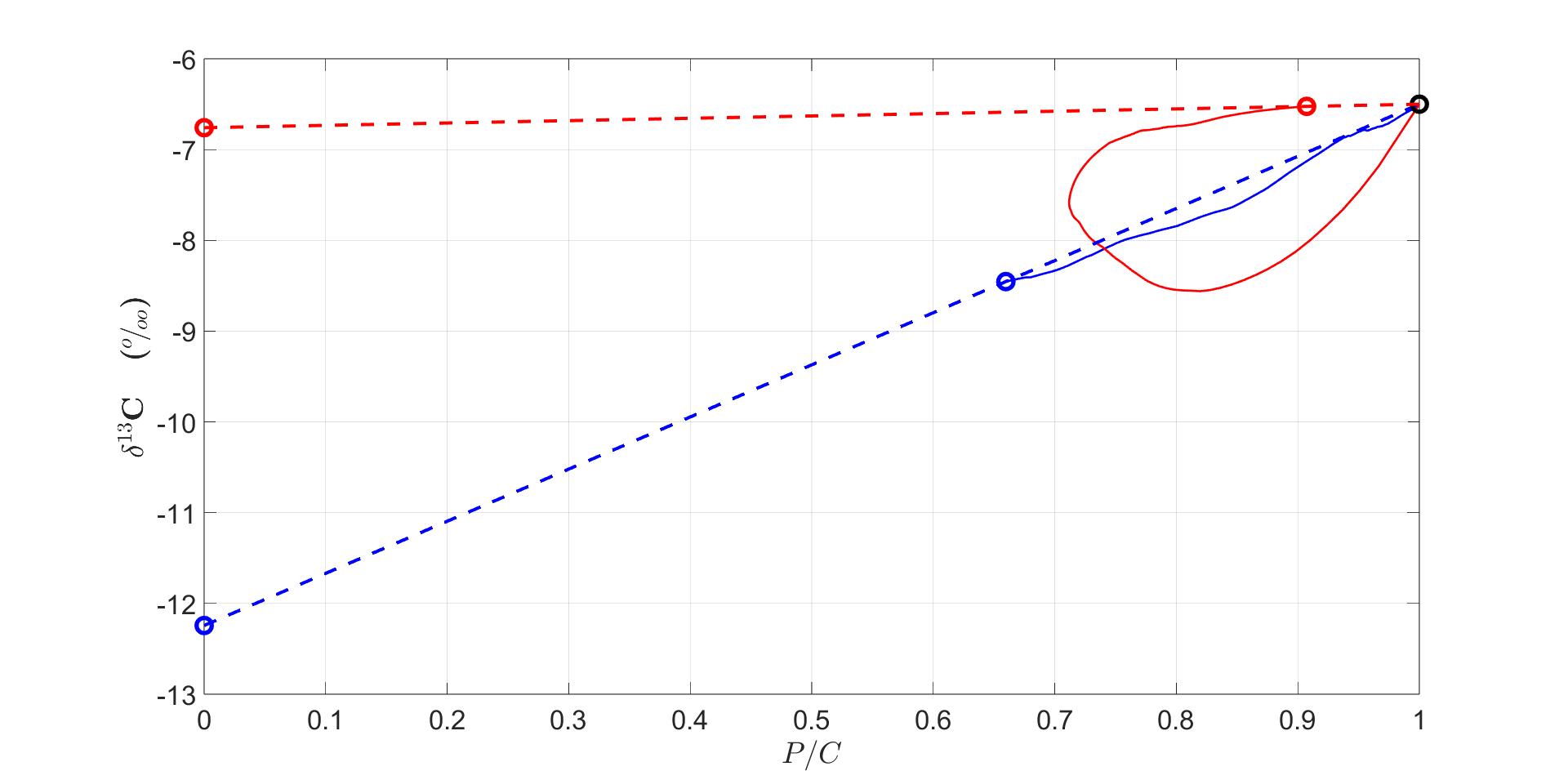}
\caption{ The continuous blue line is  a Keeling plot for the real emissions of  Fig. \ref{EC1} over a 175 year time span. The red line is a similar Keeling for the hypothetical, time reversed emissions of Fig. \ref{EC2}. As for the original Keeling plot of (\ref{ke2}) the atmospheric isotope delta values $\delta^{13}$C $= \delta_{cv}$ are plotted versus the inverse  $1/C$, of the carbon content $C$ of the atmosphere for times in the industrial era. The preindustrial carbon concentration is $P = 280$ ppm.   For the real emissions of  Fig. \ref{EC1}, a straight line connecting the data of 1850 with that of 2025, and shown as the dashed blue line, extrapolates to $\delta^{13}$C $= -12.24 \perthou$ for $1/C\to 0$. But one can get a range of larger or smaller intercepts with other extrapolations. For the time reversed data of Fig. \ref{EC2}, the red dashed line shows an analogous, but clearly meaningless extrapolaton to $\delta^{13}$C $= -6.76 \perthou$ when $1/C\to 0$.  In both cases above, the changes of $C$ and $\delta^{13}$C are driven by emissions of fossil fuels.}
\label{Kplot}
\end{centering}
\end{figure}
\section{Time-reversed emissions}
In Fig. \ref{EC2} we show values of total atmospheric carbon  $C$  and its isotope delta value $\delta^{13}$C  predicted by the model of WH in the hypothetical case that emissions occur in a time-reversed way to that of Fig. \ref{EC1}. Maximum emissions occur in the year 1850. With sporadic exceptions, emissions decline afterward until the year 2025.  Unlike Fig. \ref{EC1}, no observational data is available for Fig. \ref{EC2} but the qualitative features are easy to understand.  The carbon content $C$ of the atmosphere increases rapidly once fossil fuel emissions begin in the hypothetical year 1850, reaching a peak value of about 393 ppm in the year  1907.  Because of the addition of ``light" carbon from fossil fuel emissions, values of $\delta^{13}$C decrease rapidly to a minimum of about -8.6 $\perthou$ in the year 1867, and recover quickly after that because of relatively rapid exchange of carbon isotopes with reservoirs in the land and oceans.

Figure \ref{Kplot} shows Keeling plots, as described by (\ref{ke2}) for the real emissions of Fig. \ref{EC1} and for the time-reversed hypothetical emissions of Fig. \ref{EC2}.
Unlike the original Keeling data, that was acquired over a day or less of measurement time, the data for the 175-year record of Fig. \ref{Kplot} does not resemble straight lines with respect to $1/C$. There is no theoretical reason that plots of $\delta^{13}$C versus $1/C$ should be straight lines for time scales as long as decades. For the hypothetical, time-reversed emission scenario of Fig. \ref{EC2} the red-line plot of $\delta^{13}$C versus $1/C$ is almost a closed loop and could hardly differ more from a straight line.

K\"ohler {\it et al.}\,\cite{KFSM} have pointed out many of the same limitations of traditional Keeling plots that  we discuss above. They nicely summarize these as: “Keeling plots have also been used in paleo climate research in the past years.  However, one of the fundamental limitations of the Keeling plot approach, which is its restriction to fast exchange processes, has not been taken into account adequately in these studies.”  
\section{Conclusions}

The main points of this paper are:
\begin{itemize}
\item{In Charles Keeling's original work, where data was taken in less than one day's time, ``Keeling plots" or graphs of measured isotope delta values  $\delta^{13}$C versus $1/C$, the inverse concentration of CO$_2$, were fully justified and provided valuable information about the source of carbon added to the atmosphere.}
\item{For measurements taken over decades or centuries,  Keeling plots provide little information about the causes of long-term changes of $C$ and   $\delta^{13}$C. The mix of carbon added to the atmosphere from fossil fuels and from natural land and ocean sources varies from year to year.  As shown in Fig. \ref{Kplot},  realistic models of the time evolution of $C$ and $\delta^{13}$C of the atmosphere do not look like straight lines when plotted on a $1/C$\,--\,$\delta^{13}$C graph.  There is no theoretical reason they should look like straight lines. }

\item{As shown in Fig. \ref{EC1},  the predictions of the simple, two-parameter model of WH, which assumes that changes in
 $\delta^{13}$C and $C$ are 100\% due to fossil fuel emissions, are in good agreement with observations. The model predictions for measurements over time scales of a day or less are identical to those of the original Keeling paper\,\cite{Keeling1}.}
\end{itemize}
\section*{Acknowledgements}
WvW and WH would like to thank their respective universities, York and Princeton, for support.
\appendix
\section{Appendix}
\subsection{The model of WH\label{b}}
In the model of WH, the numbers $C_{12}$ and  $C_{13}$ of atmospheric $^{12}$C and $^{13}$C  isotopes, are taken to be the elements of a time-dependent, $2\times 1$ vector WH(1),
\begin{equation}
|C\rangle = \left [\begin{array}{l}C_{12}\\ C_{13}\end{array}\right].
\label {b2}
\end{equation}
In analogy to (\ref{b2}),  the flux of fossil fuel carbon into the atmosphere is given by WH(8)  as  a time-dependent vector
\begin{equation}
|F\rangle = \left [\begin{array}{l}F_{12}\\ F_{13}\end{array}\right].
\label {b3}
\end{equation}
The preindustrial values of $|C\rangle$ are given by WH(5) as the time-independent vector
\begin{equation}
|P\rangle = \left [\begin{array}{l}P_{12}\\ P_{13}\end{array}\right] = P|U_1\rangle,
\label {b4}
\end{equation}
where the basis column  vector is
\begin{equation}
|U_1\rangle= \left [\begin{array}{l}p_{12}\\ p_{13}\end{array}\right].
\label {b6}
\end{equation}
Here
\begin{equation}
\left [\begin{array}{l}p_{12}\\ p_{13}\end{array}\right]=\frac{1}{P} \left [\begin{array}{l}P_{12}\\ P_{13}\end{array}\right]\quad\hbox{where}\quad
 P_{12}+P_{13}=P\quad\hbox{and}\quad p_{12}+p_{13}=1.
\label {b8}
\end{equation}
Supplementing (\ref{b6}) with a second basis vector  $|U_2\rangle$ gives two independent column vectors, defined by WH(31) as
\begin{equation}
|U_1\rangle= \left [\begin{array}{l}p_{12}\\ p_{13}\end{array}\right]\quad\hbox{and}\quad |U_2\rangle= \left [\begin{array}{r}-1\\ 1\end{array}\right].
\label {b10}
\end{equation}
Reciprocal row vectors  of (\ref{b10}) are
\begin{equation}
\langle U_1|=\big[1\quad 1\big]\quad\hbox{and}\quad\langle U_2|=\big[-p_{13}\quad p_{12}\big].
\label {b12}
\end{equation}
One can verify that the basis vectors (\ref{b10}) and (\ref{b12}) are orthonormal and complete,
\begin{equation}
\langle U_p|U_q\rangle = \delta_{pq}\quad\hbox{and}\quad |U_1\rangle\langle U_1|+|U_2\rangle\langle U_2|= \left [\begin{array}{c c}1&0\\0&1\end{array}\right].
\label {b14}
\end{equation}
 A damping matrix is defined by WH(39) as
\begin{eqnarray}
\Gamma &=&|U_1\rangle\gamma_1\langle U_1|+|U_2\rangle\gamma_2\langle U_2|\nonumber\\
& =& \left [\begin{array}{ccc}p_{12}\gamma_1+p_{13}\gamma_2&\quad&p_{12}(\gamma_1-\gamma_2)\\ p_{13}(\gamma_1-\gamma_2)&\quad& p_{13}\gamma_1+p_{12}\gamma_2\end{array}\right].
\label {b16}
\end{eqnarray}
As already mentioned in connection with (\ref{ke14}), 
 $\gamma_1=1/60$ years and $\gamma_2=1/8$ years give good agreement between observations and model predictions.

The time evolution of carbon isotopes in the atmosphere is 
given by WH(38) as a {\it leaky integrator equation}\,\cite{li},
\begin{eqnarray}
\frac{d}{dt} \left(|C\rangle -|P\rangle\right )=\frac{d}{dt} |C\rangle =|\dot C\rangle=
-\Gamma \left(|C\rangle -|P\rangle\right )+|F\rangle.
\label {b18}
\end{eqnarray}
As shown in WH(45), the physically acceptable solution to (\ref{b18}) is
\begin{eqnarray}
|C\rangle -|P\rangle&=&\int_{t_0}^t dt'\,e^{-\Gamma(t-t')}|F'\rangle\nonumber\\
&=&\int_{t_0}^t dt'\,\left(e^{-\gamma_1(t-t')}|U_1\rangle\langle U_1|F'\rangle+ e^{-\gamma_2(t-t')}|U_2\rangle\langle U_2|F'\rangle\right).
\label {b20}
\end{eqnarray}
Here $|C\rangle$ is the carbon isotope content (\ref{b2}) of the atmosphere at the observation time $t$, and $|F'\rangle$ is the fossil fuel flux (\ref{b3})  at the source time $t'$.

Multiplying (\ref{b2}) on the left with $\langle U_2|$ of (\ref{b12}) and using the definition (\ref{ke4a}) of isotope delta values we find
\begin{eqnarray}
\langle U_2|C\rangle&=&-p_{13}C_{12}+p_{12}C_{13}\nonumber\\
&=&p_{13}C_{12}\left(-1+\frac{p_{12}C_{13}}{p_{13}C_{12}}\right)\nonumber\\
&=&p_{13}C_{12}\delta_{cp}.
\label {b22}
\end{eqnarray}
In like manner we can write
\begin{equation}
\langle U_2|F\rangle=p_{13}F_{12}\delta_{fp}, \quad\langle U_2|\dot C\rangle=p_{13}\dot C_{12}\delta_{{\bf \dot c}p}\quad\hbox{and}\quad \langle U_2|P\rangle=p_{13}P_{12}\delta_{pp}=0.
\label {b24}
\end{equation}
Noting from (\ref{b14}) and (\ref{b16}) that $\langle U_2|$ is a left eigenvector of $\Gamma$ with eigenvalue $\gamma_2$,
\begin{equation}
\langle U_2|\Gamma =\langle U_2|\gamma_2,
\label {b26}
\end{equation}
we multiply both sides of (\ref{b18}) on the left by $\langle U_2|$, and we use  (\ref{b22}) and (\ref{b24}) to find
\begin{equation}
\dot C_{12}\delta_{{\bf \dot c}p}=-\gamma_2C_{12}\delta_{cp}+F_{12}\delta_{fp}.
\label {b28}
\end{equation}
To order $\delta$ we can write
\begin{equation}
\dot C_{12}=p_{12}\dot C,\quad C_{12}=p_{12} C,\quad \quad\hbox{and}\quad F_{12}=p_{12} F,
\label {b30}
\end{equation}
so (\ref{b28}) becomes
\begin{equation}
\frac{d C}{dt}\delta_{{\bf \dot c}p}=-\gamma_2C\delta_{cp}+F\delta_{fp}.
\label {b32}
\end{equation}
Adding $\delta_{pv}dC/dt$ to both sides of (\ref{b32}) and noting from (\ref{ke4b}) that $\delta_{{\bf \dot c}v}=\delta_{{\bf \dot c}p}+\delta_{pv}$ we find
\begin{eqnarray}
\frac{d C}{dt}\delta_{{\bf \dot c}v}&=&F\delta_{fp}-\gamma_2C\delta_{cp}+\frac{d C}{dt}\delta_{pv}\nonumber\\
&=&\frac{d}{dt}\left (C \delta_{cv}\right)
\label {b34}
\end{eqnarray}
The second line of (\ref{b34}) follows from (\ref{bkp14}). Eq. (\ref{b34}) is a model-based derivation of  (\ref{bkp2}), in contrast to the model-independent derivation (\ref{a18}).

From inspection of (\ref{b2}), (\ref{b3}), (\ref{b4}) and (\ref{b12}) we see that
\begin{eqnarray}
\langle U_1|C\rangle &=& C_{12}+C_{13} = C,\nonumber\\
\langle U_1|F\rangle &=& F_{12}+F_{13} = F,\nonumber\\
\langle U_1|P\rangle &=& P_{12}+P_{13} =P.
\label {b36}
\end{eqnarray}
Multiplying both sides of (\ref{b20}) on the left by $\langle U_1| $ and using (\ref{b36}) gives (\ref{ke8}).  Multiplying both sides of (\ref{b20}) on the left by $\langle U_2| $ and using (\ref{b22}), (\ref{b24}) and (\ref{b30}) gives (\ref{ke10}).

The theory outlined above relates three quantities that can be measured with some precision: (1) the carbon contant $C$ of the atmosphere, (2) the isotope delta value  $\delta^{13}{\rm C} = \delta_{cv}$ of the atmosphere, and (3) the fossil fuel emissions $F$ of carbon into the atmosphere.  The theory does not track carbon exchanges with individual land and ocean reservoirs, since these cannot be measured with precisions comparable to measurents of $C$, $\delta^{13}$C and $F$. Instead,
the effects of all land and ocean reservoirs are subsumed into the two time constants that are determined by observation. The first time constant, $\tau_1= 60$ years is the characteristic time needed for excess atmospheric carbon, $C$, to decay back to the preindustrial value, $P = 280$ ppm, as a result of exchanges with ``deep" reservoirs in the land and oceans.  The second time constant, $\tau_2= 8$ years is the characteristic time needed for isotope imbalances, measured by the product $C\delta_{cp}$, to decay back to  the preindustrial value $P\delta_{pp}=0$.  The shortness of $\tau_2$ compared to $\tau_1$ is mostly a consequence of yearly removal of large amounts of carbon from the atmosphere by photosynthesis during growing seasons of plants, and the steady return of carbon to the atmosphere by respiration of organic matter all year round. Both processes involve substantial fractionation of the carbon isotopes.  The model of WH is consistent with {\it Occam's Razor}\,\cite{or} or the {\it Law of Parsimony}: ``The simplest explanation for some phenomenon is more likely to be accurate than more complicated explanations."
\subsection{The added carbon delta value\label{a}}

Denote the isotope delta value of carbon in the current atmosphere by
\begin{equation}
\delta^{13}{\rm C}=\delta_{cv}=\frac{C_{13}V_{12}}{C_{12}V_{13}}-1. \label {a2}
\end{equation}
We multiply both sides of (\ref{a2}) by the total carbon abundance by
\begin{equation}
C=C_{12}+C_{13}\label {a4}
\end{equation}
and differentiate to find
\begin{eqnarray}
d\left(C\delta_{cv}\right)&=&\delta_{cv} dC+\frac{C V_{12}dC_{13}}{C_{12}V_{13}}
-\frac{CC_{13} V_{12}dC_{12}}{C_{12}^2V_{13}}\nonumber\\
&=&\delta_{cv} dC+\left(\frac{V_{12}dC_{13}}{V_{13}dC_{12}}
-\frac{C_{13} V_{12}}{C_{12}V_{13}}\right)\frac{CdC_{12}}{C_{12}}\nonumber\\
&=&\delta_{cv} dC+\left(\delta_{{\bf \dot c}v}-\delta_{cv}\right)\frac{CdC_{12}}{C_{12}}
\label {a6}
\end{eqnarray}
Here the isotope delta value of the carbon increment to the atmosphere (in a time $dt$) is
\begin{eqnarray}
\delta_{{\bf \dot c}v}=\frac{V_{12}\,dC_{13}}{V_{13}\,dC_{12}}-1.
\label {a8}
\end{eqnarray}
Writing (\ref{a8}) as
\begin{eqnarray}
dC_{13}=\frac{V_{13}}{V_{12}}(1+\delta_{{\bf \dot c}v})dC_{12},
\label {a9a}
\end{eqnarray}
and using this with the differential of (\ref{a4})  
\begin{eqnarray}
dC=dC_{12}+dC_{13},
\label {a9b}
\end{eqnarray}
we find
\begin{equation}
dC=\left(1+\frac{V_{13}}{V_{12}}(1+\delta_{{\bf \dot c}v})\right)dC_{12}.\label {a10}
\end{equation}
In like manner, we can use (\ref{a2}) and (\ref{a4}) to write
\begin{equation}
C=\left(1+\frac{V_{13}}{V_{12}}(1+\delta_{cv})\right)C_{12}.\label {a12}
\end{equation}
Dividing the left side of (\ref{a10}) by the left side of (\ref{a12}), and dividing the right side of (\ref{a10}) by the right side of (\ref{a12})
we find
\begin{eqnarray}
\frac{dC}{C}
&=&\frac{\left(\frac{V_{12}+V_{13}}{V_{12}}+\frac{V_{13}}{V_{12}}\delta_{{\bf \dot c}v}\right)}
{\left(\frac{V_{12}+V_{13}}{V_{12}}+\frac{V_{13}}{V_{12}}\delta_{cv}\right)}\frac{dC_{12}}{C_{12}}\nonumber\\
&=&\frac{\left(1+\frac{V_{13}}{V_{12}+V_{13}}\delta_{{\bf \dot c}v}\right )}
{\left(1+\frac{V_{13}}{V_{12}+V_{13}}\delta_{cv}\right )}\frac{dC_{12}}{C_{12}}\nonumber\\
&=&\left(1+\frac{V_{13}}{V_{12}+V_{13}}(\delta_{{\bf \dot c}v}-\delta_{cv})\right )\frac{dC_{12}}{C_{12}}.
\label {a14}
\end{eqnarray}
To order $\delta$ we can use (\ref{a14}) to write
\begin{equation}
\frac{dC_{12}}{C_{12}}=\left(1-\frac{V_{13}}{V_{12}+V_{13}}(\delta_{{\bf \dot c}v}-\delta_{cv})+\cdots\right )\frac{dC}{C}.
\label {a16}
\end{equation}
Using (\ref{a16}) we can write  (\ref{a6}) to order $\delta$ as
\begin{equation}
d\left(C\delta_{cv}\right)=\delta_{{\bf \dot c}v}dC,
\label {a18}
\end{equation}
from which  (\ref{bkp2}) follows.


\begin{thebibliography}{99} 

\bibitem{Keeling1} C. D. Keeling, {\it The concentrations and isotopic abundances of atmospheric carbon dioxide in rural areas}, Geochemica and Cosmochemica Acta, {\bf 13}, 322 (1958).

\bibitem{CS} J. Cohler and W. Soon, {\it Mathematical Falsification of the Fossil-Dominant Hypothesis for Rising Atmospheric CO$_2$ Using the Keeling Relation}, Science of Climate Change,\, {\bf 6.4},\,81 (2026)

\bibitem{KFSM} P. K\"ohler, H. Fischer, J. Schmitt and G Munhoven,  {\it On the application and interpretation of Keeling plots in paleoclimate research -- deciphering $\delta^{13}$C of atmospheric CO$_2$ measured in ice cores}, Biogeosciences {\bf 3}, 539-556 (2006).

\bibitem{WH}  W. A. van Wijngaarden and W. Happer, {\it Variations of atmospheric $^{12}$CO$_2$ and $^{13}$CO$_2$ from the year 1000 to 2024}, 
arXiv: 2609.38063v1, Sept. 29, 2026.

\bibitem{EHB}F. Engelbeen, R. Hannon and D. Burton, {\it The Human Contribution to Atmospheric Carbon Dioxide}, (2024).
\url{https://co2coalition.org/wp-content/uploads/2024/12/Human-Contribution-to-Atmospheric-CO2-digital-compressed.pdf}

\bibitem{emissions} Global Carbon Emissions,\\  \url{https://globalcarbonbudget.org/download/2371/?tmstv=176281725}

\bibitem{Fried} P. Friedlingstein et al, {\it Global Carbon Budget 2025}, Earth System Sci. Data, {\bf 18}, 3211-3288 (2026).

\bibitem{Lan} X. Lan and R. Keeling, {\it Trends in CO$_2$, CH$_4$, N$_2$O, SF$_6$: Trends in Atmospheric Carbon Dioxide: Mauna Loa CO$_2$ Annual Mean Data}. NOAA Global Monitoring Laboratory, Boulder, CO, USA, (2026). \url{https://gml.noaa.gov/webdata/ccgg/trends/co2/co2_annmean_mlo.txt}

\bibitem{Etheridge}D. M. Etheridge et al, {\it Natural and Anthropogenic Changes in Atmospheric CO$_2$ Over the Last 1000 Years from Air in Antarctic Ice and Firn}, J. Geophys. Res. {\bf 101} (D2), 4115–4128 (1996).

\bibitem{Keeling0} R. F. Keeling, S. C. Piper, A. F. Bollenbacher and S. J. Walker, {\it Ice-Core Merged Products: Yearly Spline. Scripps CO$_2$ Program}, Scripps Institution of Oceanography, University of California, La Jolla, CA, USA (2022). \url{https://keelinglabsites.ucsd.edu/websitedataco2/spline_merged_ice_core_yearly.csv}

\bibitem{MacFarling} C. MacFarling Meure et al, {\it Law Dome CO$_2$, CH$_4$ and N$_2$O Ice Core Records Extended to 2000 Years BP}, Geophys. Res. Lett. {\bf 33}, L14810 (2006).

\bibitem{Rubino1} M. Rubino et al, {\it Law Dome, Antarctica 2000 Year Ice Core CO$_2$, CH$_4$, N$_2$O and $\delta^{13}$C-CO$_2$ Data}, World Data Service for Paleoclimatology, Boulder, CO, USA, and NOAA Paleoclimatology Program, National Centers for Environmental Information (NCEI), (2024).
 \url{https://www.ncei.noaa.gov/pub/data/paleo/icecore/antarctica/law/law2018d13c-co2-noaa.txt}

\bibitem{Rubino2} M. Rubino et al, 
{\it Revised Records of Atmospheric Trace Gases CO$_2$, CH$_4$, N$_2$O, and $\delta^{13}$C CO$_2$ over the last 2000 years from Law Dome, Antarctica},
Earth System Science Data, {\bf 11} (3), 473–492 (2019). \url{https://doi.org/10.5194/essd-11-473-2019}

\bibitem{Keeling} R. F. Keeling, E. J. Morgan and C. D. Keeling, {\it Atmospheric Flask CO$_2$ and Isotopic Data Sets – Multiple Sampling Stations (Archive 2024-04-19)},  Scripps CO$_2$ Program Data, UC San Diego Library Digital Collections. \url{ https://doi.org/10.6075/J0HQ3X30}

\bibitem{Francey} R. J. Francey {\it et al.},  {\it A 1000-year high precision record of $\delta^{13}$C in
atmospheric CO$_2$} Tellus, {\bf 51B}, 170 (1999).

\bibitem{PD} Pee Dee Belemnite, \url{https://pubmed.ncbi.nlm.nih.gov/35312289/}

\bibitem{aPD}R. A. Werner and W. A Brand,  {\it Referencing strategies and techniques in stable isotope ratio analysis}, Rapid Communications in Mass Spectrometry, {\bf 15}, 501-519 (2001).

\bibitem{bPD}P. J. H. Dunn et al, {\it Redetermination of R(\,$^{13}$C/\,$^{12}$C) for Vienna Peedee Belemnite}, Rapid Comm. in Mass Spectrometry, John Wiley, (2024).\\
\url{https://analyticalsciencejournals.onlinelibrary.wiley.com/doi/10.1002/rcm.9773}

\bibitem{IRF}Impulse Response Function,\\
\url{https://mathworld.wolfram.com/ImpulseResponseFunction.html}

\bibitem{PVF}Present Value Factor,\\ \url{ https://www.wallstreetprep.com/knowledge/present-value-factor-pvf/}

\bibitem{Green} Green's Functions,\\
\url{https://people.uncw.edu/hermanr/mat463/odebook/book/greens.pdf}

\bibitem{Miller} J. B. Miller and P. P. Tans, {\it Calculating isotopic fractionation from atmospheric
measurements at various scales},  Tellus, {\bf 55B}, 207–214  (2003).

\bibitem{Shalan}A. Al-Shalan {it et al.} {\it Methane emissions in Kuwait: Plume identifation, isotopic characterization and inventory verification},
Atmosphere Environment, {\bf 268}, 118763 (2022).\\
\url {https://doi.org/10.1016/j.atmosenv.2021.118763}

\bibitem{li}Leaky Integrator Equations,
\url{https://en.wikipedia.org/wiki/Leaky_integrator}

\bibitem{filter}RC Circuits, \url{https://en.wikipedia.org/wiki/RC_circuit}

\bibitem{or}Occam's Razor, \url{https://math.ucr.edu/home/baez/physics/General/occam.html}

\end{thebibliography}
\end{document}